\documentclass[preprint,11pt]{elsarticle}
\usepackage{amsmath,amssymb}
\usepackage{graphicx,booktabs,xcolor,url}
\usepackage[margin=2.6cm]{geometry}
\usepackage{tikz}
\usetikzlibrary{arrows.meta,positioning,calc}
\usepackage[colorlinks=true,allcolors=blue!50!black]{hyperref}
\definecolor{colA}{HTML}{1F5FA8}\definecolor{colB}{HTML}{B5480F}\definecolor{colC}{HTML}{3B7A57}\definecolor{gapfill}{HTML}{F6E3D5}
\newcommand{\dd}{\mathrm{d}}
\newcommand{\Li}{\mathrm{Li}}
\newcommand{\GeV}{\,\mathrm{GeV}}
\newcommand{\TeV}{\,\mathrm{TeV}}
\newcommand{\one}{\mathbf{1}}
\newcommand{\as}{\alpha_s}
\newcommand{\gap}{\mathrm{gap}}
\newcommand{\jets}{\mathrm{jets}}

\journal{Computer Physics Communications}

\begin{document}
\begin{frontmatter}
\title{Classical and quantum feature maps as implicit integrators for non-global logarithms}
\author[a]{Tariq Mahmood\texorpdfstring{\corref{cor1}}{}}
\ead{tariqmahmood.chep@pu.edu.pk}
\cortext[cor1]{Corresponding author}
\author[b]{Aftab Ahmad\texorpdfstring{\corref{cor1}}{}}
\ead{aftabahmad@gu.edu.pk}
\author[c,d]{Alfredo Raya\texorpdfstring{\corref{cor1}}{}}
\ead{alfredo.raya@umich.mx}
\author[e]{HassabAlla M.A. Mahmoud}




\affiliation[a]{organization={Center for High Energy Physics, University of the Punjab,  Lahore 54590, Pakistan.}}
\affiliation[b]{organization={Institute of Physics, Gomal University, 
D.I.~Khan 29220, Khyber Pakhtunkhwa, Pakistan}}
\affiliation[c]{organization={Facultad de Ingenier\'ia El\'ectrica, 
Universidad Michoacana de San Nicol\'as de Hidalgo, 
Edificio Omega, Ciudad Universitaria, 
Morelia, Michoac\'an 58030, Mexico}}
\affiliation[d]{organization={Centro de Ciencias Exactas, 
Universidad del B\'io-B\'io, 
Casilla 447, Chill\'an, Chile}}
\affiliation[e]{organization={Department of Physics, College of Science, King Khalid University, postcode 61413, Abha, Saudi Arabia}}

\begin{abstract}
Energy vetoes in a restricted angular region generate non-global logarithms, whose resummation requires the nonlinear evolution of correlated soft emissions. Physics-informed networks and variational quantum circuits have been proposed as solvers for equations of this kind. We show that, when the features are held fixed and the readout is fitted by least squares, both are implicit Runge--Kutta methods whose coefficients follow from the feature map alone. Two numbers, the defects of the first two order conditions, then predict the error of the leading-logarithmic evolution without any fitted parameter. The prediction agrees with the measured error to be better than five percent for seven-function circuits at fifty or more time windows. It also explains why refining the time grid does not help: a map that cannot represent a linear function of time defines an inconsistent method. Adding that function restores consistency in exact arithmetic. Circuits designed from the order conditions, without solving the evolution equation, improve the measured accuracy by factors from about fifty to more than $10^5$. A polynomial basis of the same size remains more accurate and cheaper. With the time step under control, we take the angular problem to the continuum with two independent regulators and obtain the survival probability deep in the tail, where finite-resolution results overestimate it by about thirty per cent. At next-to-leading accuracy we verify the hard, soft and running contributions independently, and we present matched gap fractions for lepton and hadron colliders.
\end{abstract}

\end{frontmatter}

\section{Introduction}

A veto on the energy that enters a rapidity interval constrains radiation in that interval and leaves the rest of the event untouched. Soft gluons do not respect the boundary. One emitted outside the interval can radiate a softer one into it, and the corresponding logarithms of the veto scale appear for the first time at second order in the strong coupling \cite{DasguptaSalam2001,DasguptaSalam2002}. These are the non-global logarithms. At leading-logarithmic (LL) accuracy and in the limit of many colours they obey the nonlinear equation of Banfi, Marchesini and Smye (BMS) \cite{BMS2002}. A shower of colour dipoles gives a stochastic solution of the same equation, and extensions to finite colour are known \cite{Weigert2004,HattaUeda2013}. The equation has been expanded analytically up to five loops for the hemisphere geometry \cite{SchwartzZhu2014}, and a stereographic projection relates it to the Balitsky--Kovchegov (BK) equation that governs gluon saturation \cite{Hatta2008,Hatta2018,CaronHuot2018}.

At next-to-leading-logarithmic (NLL) accuracy one needs the two-loop anomalous dimension together with the one-loop hard and soft functions. Two formulations were completed in recent years \cite{BDM2021,BDM2022,BRX2022}, followed by predictions for lepton and hadron colliders \cite{BSX2024,Schalch2024} and by parton showers that reach the same accuracy for soft emissions \cite{PanScales2023}. The subject is still moving. Becher, Haag and Schalch have formulated subtraction schemes that remain in four dimensions, and they report that the first implementation of the two-loop kernel in the MARZILI shower left out a dependence on evanescent angles \cite{BHS2026}. Any numerical comparison at this order has to state which of these versions it refers to.

Neural methods have also entered the field. Wu, Marzani and Spannowsky explored networks for the coefficients of the logarithmic expansion \cite{WuBoost2020}, and a generative model has been trained to reproduce the LL dipole shower \cite{NestedGPT}. On the side of saturation, physics-informed networks have been used to constrain the dipole amplitude with the BK equation and scattering data \cite{KouChen2026,Dai2026}. To our knowledge, nobody has used the BMS equation itself as a residual. A parallel line of work replaces the network by a parameterized quantum circuit and fits differential equations with it \cite{Kyriienko2021}.

Neural solvers have also been applied to Schr{\"o}dinger eigenvalue problems. Classical networks have been used to solve for the charmonium spectrum \cite{MahmoodCharmoniumANN2024}, and classical and quantum physics-informed solvers have been compared on exactly solvable one-dimensional potentials and in bottomonium spectroscopy \cite{MahmoodEigenvalue2026,MahmoodBottomonium2026}. A circuit-based representation of the radial wave function has been used to compute charmonium decay observables \cite{MahmoodCharmoniumPIQNN2026}. Classical and quantum solvers have also been benchmarked on common calibrated heavy-quarkonium Hamiltonians without training on reference solutions \cite{MahmoodQuarkoniumBenchmark2026}.

The comparison with classical methods deserves care here. The output of these circuits is a short Fourier series in the input \cite{Schuld2021}, large families of them admit an exact classical surrogate \cite{Schreiber2023}, and systematic comparisons have shown that simple classical models are often better \cite{Bowles2024}. In supervised collider applications, comparisons of classical and hybrid quantum models have examined accuracy under different constraints on circuit size and input representation, including in collision-kinematics regression, trigger-like event selection and calorimeter energy reconstruction \cite{MahmoodCollisionRegression2026,MahmoodCMSTrigger2026,MahmoodCalorimeter2026}.

So what does one learn by solving an evolution equation with a feature map, classical or quantum? Here the BMS equation makes a good laboratory. It is nonlinear, it couples thousands of dipole orientations, and it can be integrated directly to high precision, which means that the error introduced by the time representation can be isolated from everything else. In this article we consider feature maps that are kept fixed while the linear readout is fitted to the residual of the equation. This setting is common in practice. It covers physics-informed extreme learning machines \cite{Huang2006,Dwivedi2020,DongLi2021} as well as circuits whose angles are chosen in a pilot run and then frozen.

Our starting point is a simple observation. A least squares fit of the residual at given nodes defines a matrix of coefficients, and with it the whole procedure becomes an implicit Runge--Kutta method. The link between collocation, neural networks and Runge--Kutta schemes has been analysed for trained networks \cite{Akrivis2025}. What we add is its consequence for fixed maps. The order conditions of the method can be evaluated before the equation is solved, they predict the error quantitatively, and they tell us how to improve the map. We use this knowledge to obtain the LL evolution in the angular continuum and to assemble the NLL gap fraction piece by piece.

Section~\ref{sec:physics} fixes the physical formulation. Section~\ref{sec:maps} develops the equivalence with implicit integrators and describes the angular solvers. Numerical results are given in Section~\ref{sec:results}, and Section~\ref{sec:discussion} discusses their scope.

\section{Physical formulation}\label{sec:physics}

\subsection{Observable and leading-logarithmic evolution}

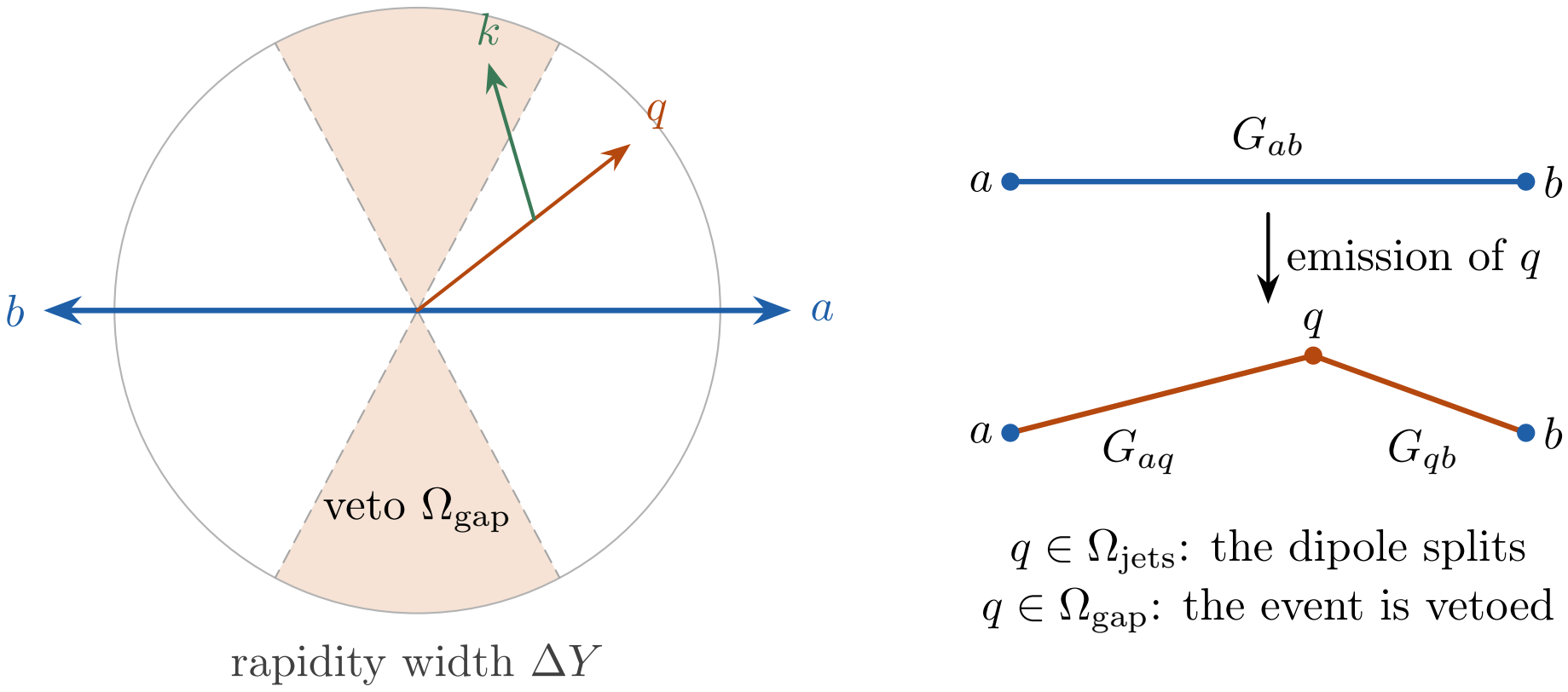
\begin{figure}[t]
\centering
\begin{tikzpicture}[>=Stealth,font=\small,line cap=round]
\begin{scope}
\clip (0,0) circle (2.35);
\fill[gapfill] (0,0)--(62:4)--(90:4)--(118:4)--cycle;
\fill[gapfill] (0,0)--(-62:4)--(-90:4)--(-118:4)--cycle;
\end{scope}
\draw[gray!60] (0,0) circle (2.35);
\foreach \a in {62,118,-62,-118} \draw[gray!70,densely dashed] (0,0)--(\a:2.35);
\draw[->,very thick,colA] (0,0)--(0:2.9) node[right]{$a$};
\draw[->,very thick,colA] (0,0)--(180:2.9) node[left]{$b$};
\draw[->,thick,colB] (0,0)--(38:2.1) node[above right=-1pt]{$q$};
\draw[->,thick,colC] (38:1.15)--(74:2.0) node[above=0pt]{$k$};
\node at (0,-1.55) {veto $\Omega_{\rm gap}$};
\node[gray!50!black] at (0,-2.75) {rapidity width $\Delta Y$};
\begin{scope}[xshift=6.6cm]
\draw[very thick,colA] (-2.0,1.0)--(2.0,1.0);
\fill[colA] (-2,1) circle (2pt) node[left,black]{$a$} (2,1) circle (2pt) node[right,black]{$b$};
\node at (0,1.35){$G_{ab}$};
\draw[->,thick] (0,0.75)--(0,0.05) node[midway,right]{emission of $q$};
\draw[very thick,colB] (-2.0,-0.95)--(0.35,-0.35)--(2.0,-0.95);
\fill[colA] (-2,-0.95) circle (2pt) node[left,black]{$a$} (2,-0.95) circle (2pt) node[right,black]{$b$};
\fill[colB] (0.35,-0.35) circle (2pt) node[above,black]{$q$};
\node at (-1.0,-1.1){$G_{aq}$}; \node at (1.2,-1.1){$G_{qb}$};
\node[align=center] at (0,-2.1){$q\in\Omega_{\rm jets}$: the dipole splits\\[1pt]$q\in\Omega_{\rm gap}$: the event is vetoed};
\end{scope}
\end{tikzpicture}
\caption{Left: energy veto in a rapidity interval of width $\Delta Y$ around the plane transverse to the hard dipole $(a,b)$. A gluon $q$ outside the interval emits a softer gluon $k$ into it. Right: the same process in terms of dipoles. An emission outside the interval replaces the parent by two daughters, and one inside it removes the event.}
\label{fig:geometry}
\end{figure}

Let $Q$ be the hard scale, $Q_0$ the veto scale and $\Omega_\gap$ a rapidity interval of width $\Delta Y$. The observable and the evolution time are
\begin{equation}
R(Q_0)=\frac{\sigma(E_T<Q_0)}{\sigma_{\rm tot}},\qquad
t(\mu_h,\mu_s)=\int_{\mu_s}^{\mu_h}\frac{\dd\mu}{\mu}\,\frac{\as(\mu)}{4\pi},
\end{equation}
where $E_T$ is the scalar sum of transverse energies inside the interval, measured with respect to the gap axis. That axis is the thrust axis in $e^+e^-$ annihilation and the beam in Drell--Yan production, where the interval is centred at the rapidity of the lepton pair. At leading colour the Born state is a back-to-back dipole. Figure~\ref{fig:geometry} shows the geometry and the branching.

For directions $a,b,q$ we define the antenna and the gap integral
\begin{equation}
W_{ab}(q)=\frac{1-\hat a\cdot\hat b}{(1-\hat a\cdot\hat q)(1-\hat q\cdot\hat b)},\qquad
A_{ab}=4C_A\int_{\Omega_\gap}\frac{\dd\Omega_q}{4\pi}\,W_{ab}(q).
\end{equation}
The survival probability of a dipole satisfies the BMS equation
\begin{equation}\label{eq:bms}
\partial_t G_{ab}=-A_{ab}G_{ab}+4C_A\int_{\Omega_\jets}\frac{\dd\Omega_q}{4\pi}\,W_{ab}(q)\left[G_{aq}G_{qb}-G_{ab}\right]\equiv B[G]_{ab},\qquad G_{ab}(0)=1 .
\end{equation}
We write $g(t)$ for $G_{ab}(t)$ at the Born dipole. If secondary branching is switched off one obtains the primary result $g_{\rm prim}=\exp(-4C_A\Delta Y\,t)$. The first non-global correction to the exponential is $k_{\rm NG}t^2$, with
\begin{equation}\label{eq:kng}
k_{\rm NG}=4C_FC_A\left[4\,\Li_2\!\left(e^{-2\Delta Y}\right)-\frac{2\pi^2}{3}\right],\qquad C_F=\frac{C_A}{2}.
\end{equation}

\subsection{One-loop soft matching and the two-loop insertion}

The NLL correction contains hard and soft matching, one insertion of the two-loop anomalous dimension, and the cusp and running-coupling terms. With $a_h=\as(\mu_h)/(4\pi)$, the insertion projected on the Born dipole is
\begin{equation}\label{eq:duhamel}
\mathcal I(t)=\int_0^t\dd s\,\omega(s)\,M(s,t-s),\qquad \omega(s)=\frac{\as(s)}{\as(\mu_h)},
\end{equation}
where $M(s,u)$ is the projection of $U_{\rm LL}(s)\,\mathcal K^{(2)}\,U_{\rm LL}(u)$ and $\mathcal K^{(2)}$ is the two-loop angular operator after the terms proportional to the one-loop kernel have been separated. Differentiating the upper limit gives the form used as a residual,
\begin{equation}\label{eq:duhamelres}
\mathcal I'(t)=\omega(t)M(t,0)+\int_0^t\dd s\,\omega(s)\,\partial_uM(s,t-s),\qquad \mathcal I(0)=0 .
\end{equation}
The right-hand side does not contain $\mathcal I$. At time $s$ a shower with a finite angular cutoff supplies the ensemble of dipoles, and the signed two-loop weights act on products of survivals over the remaining time $u$. We adopt the Lorentz subtraction scheme of Ref.~\cite{BHS2026}, including the antisymmetric term that multiplies the difference of the two colour orderings.

For a transverse-energy veto at $\mu_s=Q_0$ the soft boundary term of a dipole is
\begin{equation}\label{eq:soft0}
S_{ab}(0)=-2C_A\int_{\Omega_\gap}\frac{\dd\Omega_q}{4\pi}\,W_{ab}(q)\left[\ln\frac{W_{ab}(q)}{2}+\ln(1-z_q^2)\right],
\end{equation}
with $z_q$ the cosine relative to the gap axis. The two logarithms cancel for the Born dipole. A veto on energy instead of transverse energy drops the second one. The later evolution is the tangent of Eq.~(\ref{eq:bms}),
\begin{equation}\label{eq:tangent}
\partial_tS_{ab}=-A_{ab}S_{ab}+4C_A\int_{\Omega_\jets}\frac{\dd\Omega_q}{4\pi}\,W_{ab}(q)\left[S_{aq}G_{qb}+G_{aq}S_{qb}-S_{ab}\right]\equiv \left(DB[G]S\right)_{ab}.
\end{equation}

For the normalized NLL coefficient we use $\lambda=\as(M_Z)\ln(Q_0/M_Z)$ and the one-loop clock $t=-\ln[1+\beta_0\lambda/(2\pi)]/(2\beta_0)$. With $a=\as/(4\pi)$ the conventions are
\begin{equation}
\frac{\dd a}{\dd\ln\mu}=-2\beta_0a^2-2\beta_1a^3,\qquad K_{\rm cusp}=C_A\left(\frac{67}{9}-\frac{\pi^2}{3}\right)-\frac{10n_f}{9}.
\end{equation}
Setting $c=2\beta_0$ and $h(t)=(e^{ct}-1)/c$, the cusp and running terms contribute
\begin{equation}\label{eq:cusprun}
a_h\left\{K_{\rm cusp}\,h(t)+\frac{\beta_1}{\beta_0}\left[t\,e^{ct}-h(t)\right]\right\}g'(t).
\end{equation}
In the matched calculation the coupling and the clock are evaluated at two loops with five flavours. The running term is then already in the time variable, and only $K_{\rm cusp}J(t)\,g'(t)$ with $J(t)=\int_0^t\dd s\,a(s)$ is added.

\subsection{Hard matching and collider predictions}\label{sec:hard}

In $e^+e^-$ annihilation the real correction is the $q\bar qg$ matrix element, and the thrust axis coincides with the hardest parton in each sector of phase space. For Drell--Yan production the convolution includes the $q\bar q$, $qg$ and crossed channels with the $Z$ couplings of Ref.~\cite{Schalch2024}. With $z=Q^2/\hat s$, $y=(1+\cos\theta)/2$ and $w=y/(1-y)$ the kinematics of the emission are
\begin{equation}
p_T=\frac{Q(1-z)}{\sqrt z}\sqrt{y(1-y)},\qquad Y_{\rm em}-Y_Z=\frac12\ln\frac{w(z+w)}{1+zw},
\end{equation}
and away from the endpoints the real kernels read, in units of $\as/(4\pi)$,
\begin{align}
C^{\rm real}_{q\bar q}(z,y)&=C_F\left[\frac{2(1+z^2)}{(1-z)\,y(1-y)}-4(1-z)\right],\\
C^{\rm real}_{qg}(z,y)&=2T_F\left[\frac{z^2+(1-z)^2}{y}+2z(1-z)+(1-z)^2y\right],\qquad T_F=\frac12 .
\end{align}

Let $V(Q_0)$ be the coefficient of real emission into the gap, $K_{\rm incl}$ the inclusive NLO normalization and $C_h$ the finite Born hard coefficient after inclusive subtraction. The fixed-order result and its power correction are
\begin{equation}
R_{\rm NLO}=1-\frac{a_hV(Q_0)}{K_{\rm incl}},\qquad
\Delta R=\frac{a_h}{K_{\rm incl}}\left[-V(Q_0)+8C_F\,\Delta Y\ln\frac{Q}{Q_0}-C_h\right].
\end{equation}
With $\rho=2C_F/C_A$ and $a_s=\as(\mu_s)/(4\pi)$ the matched gap fraction is
\begin{equation}\label{eq:matched}
R_{\rm NLL+NLO}=g^\rho+\Delta R+\frac{a_h\mathcal H+a_s\mathcal S+a_h\mathcal A+\mathcal C}{K_{\rm incl}},
\end{equation}
\begin{align}
\mathcal H&=C_hg^\rho+g^{\rho-1}H_{\rm out}(t), &
\mathcal S&=\rho g^{\rho-1}\left[S(t)+g'(t)\ln(\mu_s/Q_0)\right],\nonumber\\
\mathcal A&=\rho g^{\rho-1}\mathcal I(t), &
\mathcal C&=K_{\rm cusp}J(t)\,\rho g^{\rho-1}g'(t).
\end{align}
Here $H_{\rm out}$ is the finite convolution of hard emission over the jet region. The soft scale follows a quartic profile of the form proposed in Ref.~\cite{Balsiger2019},
\begin{equation}\label{eq:profile}
\mu_s(Q_0;x_s)=Q\,\frac{x_sQ_0/Q}{x_sQ_0/Q+\left[1-Q_0/Q_{\rm end}\right]_+^4},\qquad x_s\in\{1/2,1,2\}.
\end{equation}

Table~\ref{tab:colour} gives the colour factors used in each calculation.
For the normalized NLL coefficient we use $C_F=C_A/2$ in $\beta_1$,
which gives $\beta_1=37$ for $n_f=5$ and $\beta_1=102$ for $n_f=0$.
The matched collider predictions use a five-flavour two-loop
evolution clock with $C_F=4/3$ in $\beta_1$, giving $\beta_1=116/3$
at both hard scales. At $Q=M_Z$, the leading-colour survival enters
the matched result as $g^\rho$ with $\rho=8/9$.

\begin{table}[t]
\centering\small
\caption{Colour factors, two-loop beta-function coefficients, and
endpoints of the soft-scale profile. The shower uses leading colour
throughout.}
\label{tab:colour}
\begin{tabular}{@{}llll@{}}
\toprule
Calculation & $C_F$ outside $\beta_1$ & $\beta_1$ ($n_f=5$) & $Q_{\rm end}$\\
\midrule
LL evolution & $C_A/2$ & -- & --\\
Normalized NLL coefficient & $C_A/2$ & $37$ & --\\
Matched, $Q=M_Z$ & $4/3$ & $116/3$ & $M_Z/3$ ($e^+e^-$), $M_Z$ ($pp$)\\
Matched, $Q=1\TeV$ & $C_A/2$ & $116/3$ & $1\TeV/3$\\
Fixed order, $Q=1\TeV$ & $4/3$ & -- & --\\
\bottomrule
\end{tabular}
\end{table}

\section{Fixed feature maps as implicit integrators}\label{sec:maps}

\begin{figure}[t]
\centering
\begin{tikzpicture}[>=Stealth,font=\small,
 bx/.style={draw=#1,fill=#1!8,rounded corners=2pt,align=center,inner sep=5pt,minimum height=1.15cm,text width=3.5cm},
 ar/.style={->,thick,gray!70!black}]
\node[bx=colA] (phi) {Feature map $f_k(x)$\\tanh, circuit, polynomial};
\node[bx=colA,right=0.9cm of phi] (ls) {Least squares fit\\of the residual\\at nodes $x_i$};
\node[bx=colA,right=0.9cm of ls] (rk) {Tableau $(M,\mathbf{b},\mathbf{c})$\\defect $\delta_0=\sum_j b_j-1$};
\node[bx=colB,below=1.0cm of phi] (op) {Angular operator\\$B[G]$, grid in\\rapidity, azimuth FFT};
\node[bx=colB,right=0.9cm of op] (ll) {LL survival $G(t)$\\window by window};
\node[bx=colB,right=0.9cm of ll] (nll) {NLL pieces: hard, soft,\\cusp and running};
\node[bx=colC,below=1.0cm of op] (mc) {Dipole shower\\independent cutoff};
\node[bx=colC,right=0.9cm of mc] (cont) {Continuum limit:\\two regulators};
\node[bx=colC,right=0.9cm of cont] (two) {Two-loop insertion\\shower ensemble};
\draw[ar] (phi)--(ls); \draw[ar] (ls)--(rk); \draw[ar] (op)--(ll); \draw[ar] (ll)--(nll);
\draw[ar] (rk.south)--++(0,-0.42)-|(ll.north); \draw[ar] (mc)--(cont); \draw[ar] (ll)--(cont); \draw[ar] (two)--(nll);
\end{tikzpicture}
\caption{Structure of the calculation. The feature map enters only through the coefficients of the time integrator (top). The angular operator and its linearization provide the LL survival and three of the NLL contributions (middle). Two regulators are compared in the continuum limit, and a shower ensemble supplies the two-loop insertion (bottom).}
\label{fig:workflow}
\end{figure}
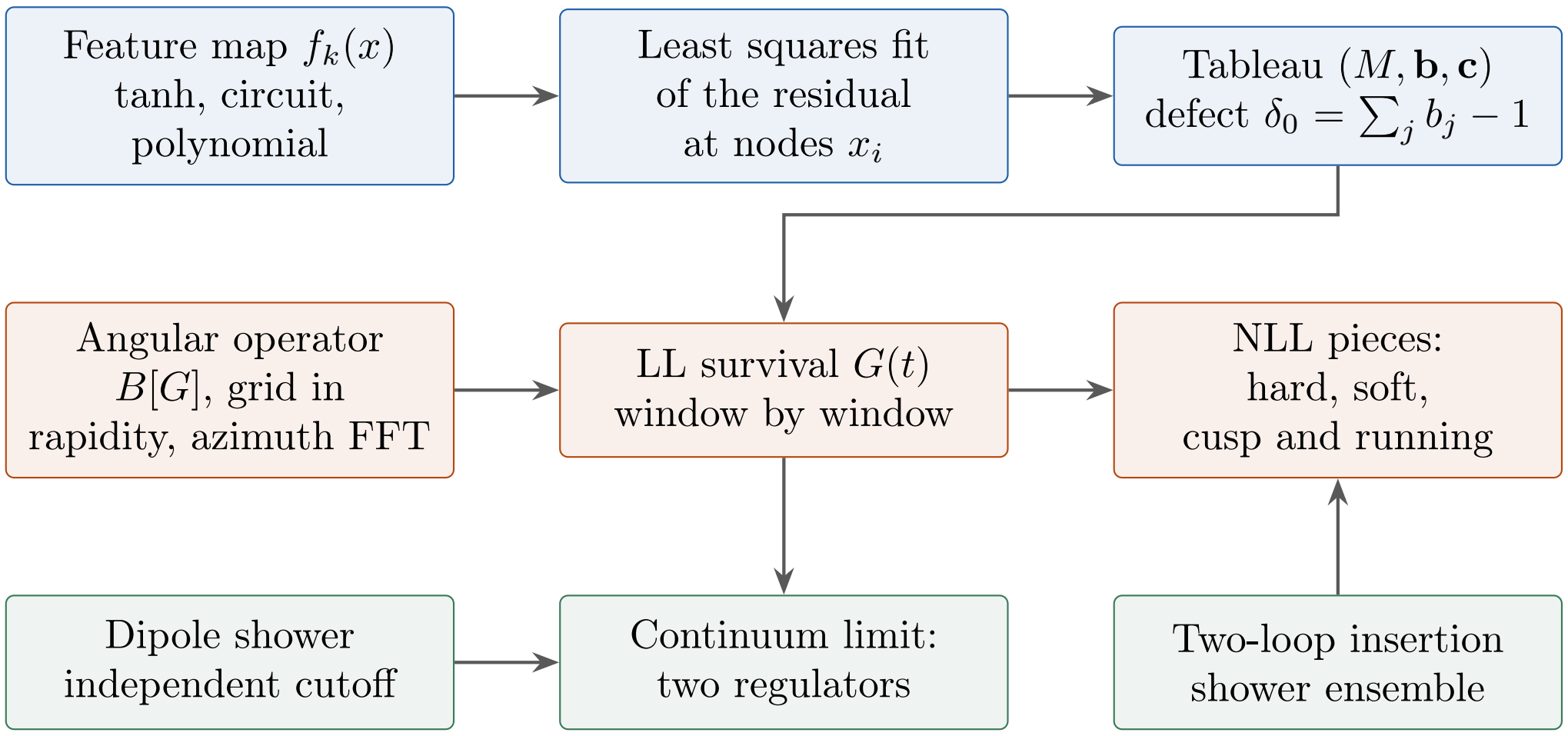

Figure~\ref{fig:workflow} gives the overall organisation of the calculation. The upper row is the subject of this section. Nothing in it depends on quantum chromodynamics.

\subsection{Trial functions and fit}

The time interval is divided into windows of length $\Delta t$. Inside a window starting at $t_w$ we set $x=(t-t_w)/\Delta t$ and write every component of the solution as
\begin{equation}\label{eq:trial}
\hat Y(t)=Y(t_w)+\sum_{k=1}^Kc_k\left[f_k(x)-f_k(0)\right],
\end{equation}
a trial form that satisfies the initial condition by construction, in the spirit of Ref.~\cite{Lagaris1998}. The features $f_k$ are the same in all windows. The readout coefficients $c_k$ minimize the residual at $N$ Gauss--Legendre nodes $x_i$,
\begin{equation}\label{eq:loss}
\mathcal L=\sum_{i=1}^N\left|\frac{1}{\Delta t}\sum_kc_kf_k'(x_i)-F\big(\hat Y(t_i)\big)\right|^2,\qquad N=12 .
\end{equation}
Since $F$ is nonlinear, the fit alternates between evaluating $F$ on the current state and solving for the coefficients by least squares with a singular value decomposition.

In the classical map the features are $f_k(x)=\tanh[0.75(x-\xi_k)]$, with eight centres $\xi_k$ equally spaced between $-1.4$ and $2.4$. Slopes and centres never change. It is therefore a physics-informed extreme learning machine \cite{Dwivedi2020}, not a trained network \cite{Raissi2019}, and we will call it the tanh map. A genuinely trained network appears only in the scalar test of Section~\ref{sec:scalar}.

\begin{figure}[t]
\centering
\begin{tikzpicture}[font=\small,g/.style={draw=#1,fill=#1!10,minimum width=1.15cm,minimum height=0.66cm,inner sep=2pt}]
\foreach \w/\y in {0/0,1/-1.05,2/-2.1}{\draw (0,\y)--(10.3,\y); \node[left] at (0,\y){$|0\rangle_{\w}$};}
\foreach \y/\l in {0/{R_Y(\phi)},-1.05/{R_Y(2\phi)},-2.1/{R_Y(3\phi)}} \node[g=colA] at (1.15,\y){$\l$};
\foreach \x/\a/\b in {2.6/0/-1.05,3.3/-1.05/-2.1,4.0/0/-2.1}{\draw[thick](\x,\a)--(\x,\b);\fill(\x,\a)circle(2pt)(\x,\b)circle(2pt);}
\foreach \y/\i in {0/0,-1.05/1,-2.1/2} \node[g=colB] at (5.35,\y){$R_Y(\theta_{\i})$};
\draw[thick](6.8,0)--(6.8,-1.22);\fill(6.8,0)circle(2pt);\draw[thick](6.8,-1.05)circle(0.17);\draw[thick](6.63,-1.05)--(6.97,-1.05);
\draw[thick](7.6,-1.05)--(7.6,-2.27);\fill(7.6,-1.05)circle(2pt);\draw[thick](7.6,-2.1)circle(0.17);\draw[thick](7.43,-2.1)--(7.77,-2.1);
\foreach \y/\i in {0/3,-1.05/4,-2.1/5} \node[g=colB] at (9.0,\y){$R_X(\theta_{\i})$};
\draw[fill=colC!10,draw=colC] (10.3,0.4) rectangle (12.1,-2.5);
\node[align=center] at (11.2,-1.05){readout\\$\langle\prod Z_i\rangle$\\7 values};
\node[colA!80!black] at (1.15,0.72){encoding}; \node at (3.3,0.72){CZ ring}; \node[colB!80!black] at (7.2,0.72){trained on a pilot, then frozen};
\end{tikzpicture}
\caption{Three-qubit circuit that defines the quantum feature map. Filled circles joined by a line are CZ gates, and a filled circle joined to a crossed circle is a CNOT. The readout consists of the seven products of Pauli $Z$ operators.}
\label{fig:circuit}
\end{figure}
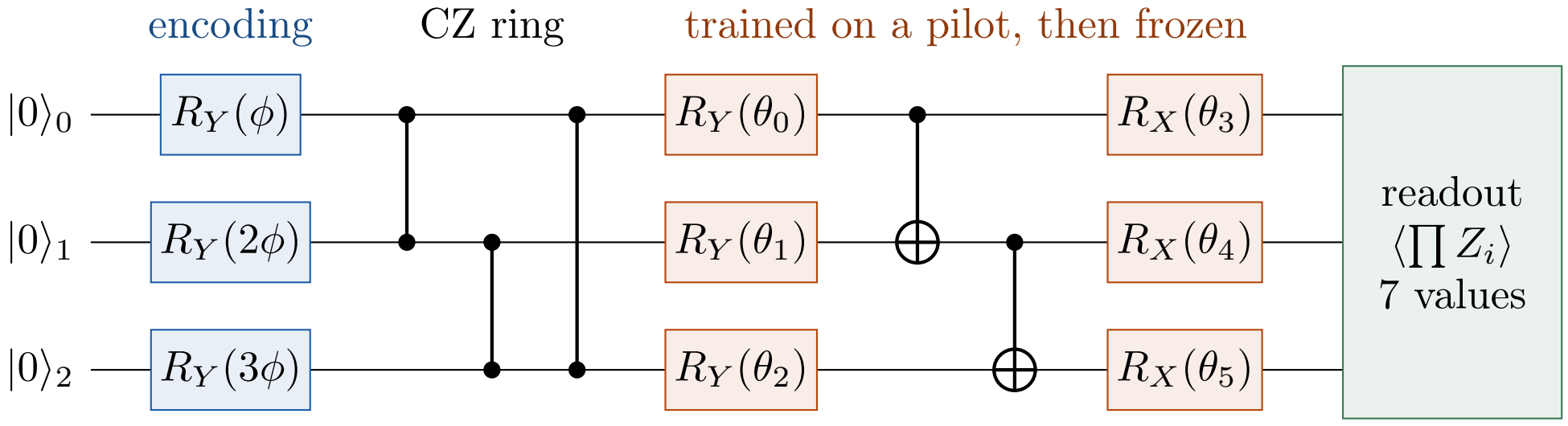

The quantum map is the three-qubit circuit of Fig.~\ref{fig:circuit}, simulated with PennyLane \cite{PennyLane} in the collider fits and with a direct state-vector code everywhere else. Time enters through rotations with angles $\phi$, $2\phi$ and $3\phi$, where $\phi=0.6(2x-1)$. After a ring of CZ gates come three trainable $R_Y$ rotations, CNOT gates from wire 0 to wire 1 and from wire 1 to wire 2, and three trainable $R_X$ rotations. The features are the seven expectation values
\begin{equation}
q_I(x;\boldsymbol{\theta})=\langle\psi(x;\boldsymbol{\theta})|\prod_{i\in I}Z_i|\psi(x;\boldsymbol{\theta})\rangle,\qquad I\subseteq\{0,1,2\},\ I\neq\emptyset .
\end{equation}
With encoding frequencies 1, 2 and 3 the highest harmonic is six, so thirteen samples of the phase determine each feature exactly \cite{Schuld2021}. The map and its derivative are evaluated from that interpolation, which is precisely a classical surrogate of the circuit in the sense of Ref.~\cite{Schreiber2023}.

\subsection{Equivalence with a Runge--Kutta method}

Let $\Phi_{ik}=f_k(x_i)$ and $\Phi'_{ik}=f_k'(x_i)$, and let $(\Phi')^+$ be the pseudoinverse. At the fixed point of the alternating fit the coefficients are $c=\Delta t\,(\Phi')^+F$, where $F$ collects the values $F_j=F(Y_j)$ at the nodes. Inserting them in Eq.~(\ref{eq:trial}) gives
\begin{align}
Y_i&=Y(t_w)+\Delta t\sum_{j=1}^NM_{ij}F_j, & M_{ij}&=\sum_k\left[f_k(x_i)-f_k(0)\right](\Phi')^+_{kj},\label{eq:rk1}\\
Y(t_{w+1})&=Y(t_w)+\Delta t\sum_{j=1}^Nb_jF_j, & b_j&=\sum_k\left[f_k(1)-f_k(0)\right](\Phi')^+_{kj}.\label{eq:rk2}
\end{align}
These are the equations of an implicit Runge--Kutta method with $N$ stages \cite{Hairer1993,Butcher2016}. Its tableau $(M,\mathbf b)$ depends on the feature map and on the nodes, and on nothing else. Classical and quantum maps are thus placed on the same footing. Whatever distinguishes them is contained in $M$ and $\mathbf b$.

When $F$ does not depend on the unknown, as in Eq.~(\ref{eq:duhamelres}), the stages decouple and only Eq.~(\ref{eq:rk2}) survives. The fit is then a quadrature rule with weights $b_j$. No equation is being solved in that case, and the accuracy of the neural representation of the NLL insertion says nothing about the insertion itself.

\subsection{Order conditions and an a priori error estimate}\label{sec:modified}

A one-step method converges as $\Delta t\to0$ only if $\sum_jb_j=1$. We define the defects of the first two order conditions,
\begin{equation}\label{eq:defects}
\delta_0=\sum_jb_j-1,\qquad \delta_1=\sum_{ij}b_iM_{ij}-\frac12 .
\end{equation}
Both vanish if the span of the features contains $x$ and $x^2$. Polynomials satisfy this trivially. A finite set of sigmoids or of trigonometric functions does not, and for them $\delta_0$ is small but different from zero. It measures how badly the derivatives $f_k'$ reproduce a constant.

The effect on the solution follows from the modified equation of the method \cite{Hairer1993}. Expanding one step in powers of $\Delta t$ and matching it to the flow of a perturbed equation we obtain, to first order in the defects,
\begin{equation}\label{eq:modified}
\tilde Y'=(1+\delta_0)F(\tilde Y)+\Delta t\,(\delta_1-\delta_0)\,DF[\tilde Y]\,F(\tilde Y)+\dots
\end{equation}
The first term is a change of clock, $t\to(1+\delta_0)t$. The second one is a perturbation along $Y''$. Writing $\tilde Y=Y+u$, the linear response satisfies $u'=DF[Y]u+\delta_0Y'+\Delta t(\delta_1-\delta_0)Y''$. The part driven by $Y'$ is solved exactly by $u=t\,Y'$, because $(tY')'=Y'+t\,DF[Y]Y'$. For the survival probability this means
\begin{equation}\label{eq:predict}
g_{\rm num}(t)-g(t)\simeq\delta_0\,t\,g'(t)+\Delta t\,(\delta_1-\delta_0)\,u_1(t),
\end{equation}
where $u_1$ is the Born component of the solution of $u_1'=DB[G]u_1+\partial_t^2G$ with $u_1(0)=0$. The same tangent operator that evolves the soft function gives $u_1$, at the cost of one extra integration.

Equation~(\ref{eq:predict}) has no free parameters. It separates what belongs to the equation, $t\,g'$ and $u_1$, from what belongs to the map, $\delta_0$ and $\delta_1$. As $\Delta t$ decreases the error does not vanish. It reaches the plateau
\begin{equation}\label{eq:plateau}
\epsilon_\infty=|\delta_0|\,\max_t|t\,g'(t)| .
\end{equation}

Two remedies suggest themselves. One may add the function $x$ to the features, which sets $\delta_0=0$ in exact arithmetic and gives a first-order method. Or one may choose the parameters of the map so that the defects are small, a task that does not involve the physical equation at all.

\subsection{Angular solvers}\label{sec:angular}

The kernel of Eq.~(\ref{eq:bms}) factorizes into functions of the pairs $(a,q)$ and $(q,b)$. In rapidity $\eta$ and azimuth $\varphi$ one has
\begin{equation}\label{eq:kernel}
\dd\Omega_q\,W_{ab}(q)=\frac{\cosh\eta_{ab}-\cos\varphi_{ab}}{(\cosh\eta_{aq}-\cos\varphi_{aq})(\cosh\eta_{qb}-\cos\varphi_{qb})}\,\dd\eta\,\dd\varphi ,
\end{equation}
so for fixed rapidities the azimuthal sum is a circular convolution. We compute it with a fast Fourier transform. The operator is then a product of matrices in rapidity for each azimuthal mode, and the soft tangent has the same structure. The cells are uniform squares of side $h$ in $(\eta,\varphi)$. They extend to $\eta=9$ for the LL curves, and the two poles are included as additional directions of zero weight. A cell that contains the parent direction is omitted, since the bracket in Eq.~(\ref{eq:bms}) vanishes there.

For the gap integral the average over azimuth can be done in closed form. With $u=|\eta_a-\eta|$ and $v=|\eta_b-\eta|$,
\begin{equation}\label{eq:gapint}
A_{ab}=2C_A\int_{-\Delta Y/2}^{\Delta Y/2}\dd\eta\,\frac{\left(\cosh\eta_{ab}-\cos\varphi_{ab}\right)\sinh(u+v)}{\sinh u\,\sinh v\left[\cosh(u+v)-\cos\varphi_{ab}\right]} ,
\end{equation}
which is elementary if $a$ and $b$ lie on opposite sides of the gap. The logarithmic growth of $A_{ab}$ at the edge of the gap limits the convergence to first order in $h$. We extrapolate with polynomials in $h$ and take the spread among fits as the uncertainty.

As an independent check we wrote a dipole shower. Emissions are generated uniformly in the rapidity and azimuth of the frame in which the dipole is back to back, with rate $4C_A$ per unit rapidity, and those closer to a parent than a laboratory angle $\theta$ with $\tan(\theta/2)=e^{-\eta_c}$ are discarded together with their virtual partners. An event ends when an emission enters the gap. The shower and the grid share Eq.~(\ref{eq:bms}) and nothing else. Their regulators, $h$ and $\eta_c$, act in different ways.

\subsection{Hard and soft contributions}

The soft boundary term in Eq.~(\ref{eq:soft0}) is a sum of products of functions of one pair, because $\ln W$ splits into three logarithms, and it is computed with the same transforms. For the hard function in $e^+e^-$ annihilation we integrate the $q\bar qg$ matrix element in the variables $\ln\sqrt{(1-x_1)(1-x_2)}$ and $\ln\sqrt{(1-x_1)/(1-x_2)}$, with $x_i$ the energy fractions. In the jet region each configuration is weighted by the product of LL survivals of its two dipoles minus the Born survival, and the soft limit is subtracted at fixed transverse momentum.

\subsection*{AI assistance in the numerical implementation}

ChatGPT (OpenAI) provided support with writing and checking selected
numerical and plotting scripts and documenting the computational checks.
The companion code and data provide the numerical procedures, inputs
and outputs for reproducing these results.

\section{Results}\label{sec:results}

\subsection{Scalar benchmark}\label{sec:scalar}

We start with the solvable model of Ref.~\cite{Schalch2024}, which fixes the sign of the insertion and distinguishes a single insertion from repeated ones,
\begin{equation}
H'=-(\Gamma+\alpha t)H,\quad L=e^{-\Gamma t},\quad C=-\tfrac12\alpha t^2L,\quad \mathcal F=e^{-\Gamma t-\alpha t^2/2},
\end{equation}
with $\Gamma=3$, $\alpha=0.5$ and $0\le t\le3$. Here $L$, $C$ and
$\mathcal F$ denote the leading term, the single insertion and the
full solution. The classical model uses a trainable tanh layer with
eight units. The quantum model uses the circuit of
Fig.~\ref{fig:circuit} with the same encoding multiplier on each wire.
Its six angles and affine readout are trained jointly using exact
statevector probabilities.

Both models use 129 collocation times and ten random initializations
(seeds 42--51). We use trust-region reflective least squares with
function, step and gradient tolerances of $10^{-12}$, $10^{-12}$
and $10^{-8}$, respectively. We also stop when the RMS of the
normalized collocation residual reaches $10^{-7}$. All ten tanh fits
reached this residual threshold. Nine circuit fits reached the
gradient tolerance and one reached the step tolerance.
Table~\ref{tab:scalar} reports the spread across initializations.

\begin{table}[t]
\centering\small
\caption{Scalar benchmark. RMSE values are computed for the
$\Gamma$-scaled curves. The Monte Carlo result uses $10^6$ histories
and is compared with the analytic averages in 30 bins. The trained
models are compared with the analytic solution at 1001 points.
For each trained model, the first line shows the median RMSE and the
second gives the minimum and maximum over ten initializations.}
\label{tab:scalar}
\begin{tabular}{lccc}
\toprule
Contribution & Monte Carlo & Trained tanh network & Trained circuit\\
\midrule
Leading term
& $2.034\times10^{-3}$
& \shortstack{$2.44\times10^{-9}$\\$[4.63\times10^{-10},\,4.56\times10^{-9}]$}
& \shortstack{$6.81\times10^{-13}$\\$[1.24\times10^{-16},\,3.59\times10^{-11}]$}\\[2pt]
Single insertion
& $1.465\times10^{-4}$
& \shortstack{$1.39\times10^{-9}$\\$[1.31\times10^{-10},\,4.65\times10^{-9}]$}
& \shortstack{$2.58\times10^{-12}$\\$[1.22\times10^{-17},\,4.37\times10^{-10}]$}\\[2pt]
Full solution
& $1.987\times10^{-3}$
& \shortstack{$3.17\times10^{-9}$\\$[8.53\times10^{-10},\,4.00\times10^{-9}]$}
& \shortstack{$7.787263\times10^{-7}$\\$[7.787255,\,7.787283]\times10^{-7}$}\\
\bottomrule
\end{tabular}
\end{table}

The scaled single insertion $\Gamma C(t)$ reaches $-0.04511$ at
$t=2/3$. Over the interval $0\le t\le3$, the maximum difference
$\Gamma|L+C-\mathcal F|$ is $0.004745$. Reversing the sign of the
insertion gives a maximum $\Gamma|L-C-\mathcal F|$ of $0.08787$,
about $18.5$ times larger.

\subsection{Test of the a priori estimate}\label{sec:apriori}

We now solve the LL equation for $\Delta Y=\ln3$ up to $t=0.2$ with different maps. With one or two windows the alternating fit diverges for all maps, so we start at five. To isolate the time error, every run uses the same angular discretization as its reference, a twelve-stage Gauss method that is converged to machine precision. The grid for the systematic scans has 12 polar nodes per jet and 24 azimuths. On this grid $\max|t\,g'|=0.475$ and $\max|u_1|=4.07$.

\begin{figure}[t]
\centering
\includegraphics[width=\linewidth]{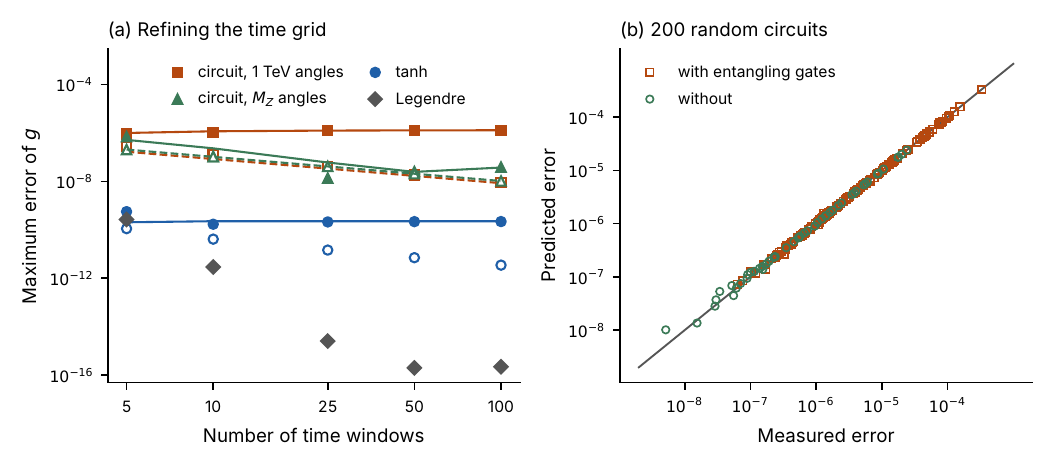}
\caption{(a) Maximum error of the LL survival against the number of time windows. Filled symbols: original maps. Open symbols: the same maps with the linear function $x$ added. Lines: Eq.~(\ref{eq:predict}). (b) Predicted against measured error with 25 windows for 200 circuits with random angles, with and without entangling gates. The line marks equality.}
\label{fig:conv}
\end{figure}

Table~\ref{tab:maps} compares the error predicted by Eq.~(\ref{eq:predict}) with the measured one for maps of similar size. With fifty windows they agree within three per cent for the tanh map, the circuits and the Fourier basis. The plateau is visible in Fig.~\ref{fig:conv}. Going from 10 to 100 windows does not improve the tanh map. For the circuit with the $M_Z$ angles the error even grows by a factor of three between 25 and 100 windows, because the two terms of Eq.~(\ref{eq:predict}) have opposite signs and partly cancel at larger steps.

\begin{table}[t]
\centering\small
\caption{Defects of the time integrators and maximum error of the LL survival with 50 windows. The last column is Eq.~(\ref{eq:predict}) evaluated with no adjustable parameter. Circuit angles are those of Table~\ref{tab:angles}. The defect $\delta_1$ of the tanh map was evaluated with 50-digit arithmetic.}
\label{tab:maps}
\begin{tabular}{lcccc}
\toprule
Map (functions) & $\delta_0$ & $\delta_1$ & Measured & Predicted\\
\midrule
Legendre (7) & 0 & 0 & $<10^{-15}$ & --\\
tanh (8) & $4.44\times10^{-10}$ & $4.44\times10^{-10}$ & $2.08\times10^{-10}$ & $2.11\times10^{-10}$\\
Fourier (7) & $1.54\times10^{-8}$ & $1.54\times10^{-8}$ & $7.27\times10^{-9}$ & $7.30\times10^{-9}$\\
Circuit, $M_Z$ angles (7) & $-1.28\times10^{-7}$ & $-3.66\times10^{-6}$ & $2.52\times10^{-8}$ & $2.46\times10^{-8}$\\
Circuit, $M_Z$ angles, plus $x$ (8) & 0 & $-1.27\times10^{-6}$ & $2.07\times10^{-8}$ & $2.07\times10^{-8}$\\
Circuit, $\Delta Y=2$ angles (7) & $2.49\times10^{-6}$ & $4.53\times10^{-6}$ & $1.15\times10^{-6}$ & $1.15\times10^{-6}$\\
Circuit, 1 TeV angles (7) & $2.74\times10^{-6}$ & $4.48\times10^{-6}$ & $1.27\times10^{-6}$ & $1.27\times10^{-6}$\\
\bottomrule
\end{tabular}
\end{table}

How general is this? We drew 150 sets of random angles for the circuit and 50 more for the same circuit with all entangling gates removed. Their errors span almost five orders of magnitude, from $5\times10^{-9}$ to $3\times10^{-4}$. Figure~\ref{fig:conv}(b) shows that the estimate follows them across the whole range. The median ratio of predicted to measured error is 1.00, and 90\% of the cases fall between 0.97 and 1.10. Entanglement does not help here. The median error is $2.8\times10^{-6}$ with the entangling gates and $5.5\times10^{-7}$ without them.

The seven Legendre polynomials have no defect at this order. Their error falls to $2.9\times10^{-12}$ with ten windows and reaches machine precision with fifty. The tanh map is limited to $2\times10^{-10}$, and the circuits of the collider fits to between $2\times10^{-8}$ and $10^{-6}$. We verified the value $\delta_0=4.443\times10^{-10}$ of the tanh map with 50-digit arithmetic, since the condition number of $\Phi'$ is $2.4\times10^6$ and rounding could have been mistaken for a defect.

On the finer angular grid, with 22 polar nodes per jet and 44
azimuthal nodes, the tanh map gives a maximum time-integration error
of $2.2\times10^{-10}$ and the circuit with the $M_Z$ angles gives
$2.6\times10^{-8}$. The implementation that also runs the NLL shower
gives $3.21\times10^{-10}$ for the tanh map and $1.46\times10^{-9}$
for the LL-trained circuit over all sampled times. We refer to this
implementation below as the shower-based code.

Table~\ref{tab:angles} lists the six angles of the LL-trained circuit.
A fixed-angle rerun reproduces the reported maximum error, which
occurs inside a window at $t=0.01125$. At the 50 window endpoints,
the measured maximum is $6.29\times10^{-10}$.
Equation~(\ref{eq:predict}) gives $9.12\times10^{-10}$ on the same
endpoints, about $45\%$ above the measured maximum.

\subsection{Consistent and designed feature maps}\label{sec:design}

Adding the linear feature restores the first order condition in
exact arithmetic. For the $M_Z$ circuit the measured error is nearly
proportional to $\Delta t$ from 25 to 100 windows
(Fig.~\ref{fig:conv}a). At 50 windows it drops from
$2.5\times10^{-8}$ to $2.1\times10^{-8}$, and
Eq.~(\ref{eq:predict}) agrees within half a per cent.
For the augmented tanh map, the derivative-feature matrix has
condition number $7.1\times10^7$. Its 50-window error is
$2.27\times10^{-10}$ in the double-precision rerun, compared with
$7.08\times10^{-12}$ in the archived run. Rebuilding the weights with
60-digit arithmetic reduces the magnitude of the first-order defect
below $6\times10^{-57}$, showing that this test is sensitive to rounding
in the tableau construction.

\begin{figure}[t]
\centering
\includegraphics[width=\linewidth]{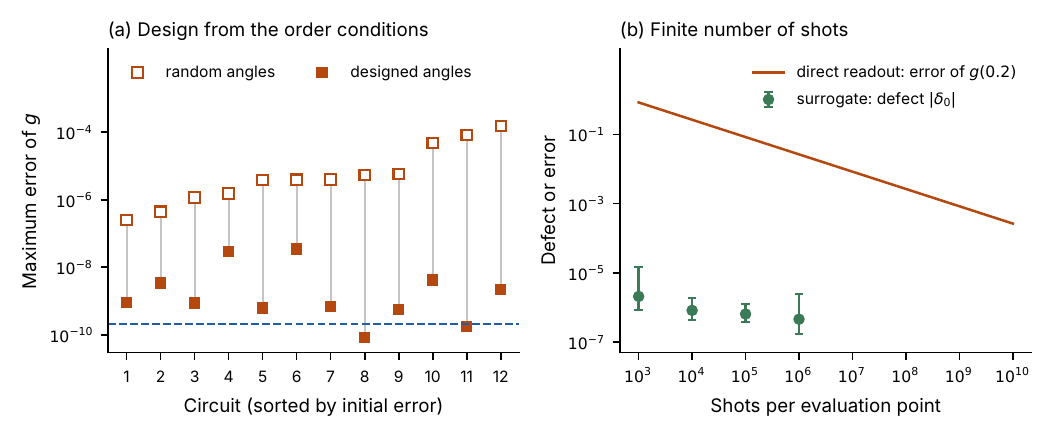}
\caption{(a) LL error with 25 windows for twelve circuits before and after their angles are chosen from the order conditions. The dashed line is the tanh map. (b) Effect of a finite number of shots. Circles: defect of a surrogate circuit rebuilt from sampled features, median and central 68\% of 200 trials. Line: statistical error of $g(0.2)$ when the readout is sampled directly in each of 50 windows.}
\label{fig:design}
\end{figure}

Designing the circuit is far more effective. Starting from twelve random sets of angles we minimized the defects of the four order conditions up to third order,
\begin{equation}
\sum_jb_j=1,\qquad \mathbf b^{\!\top}M\one=\tfrac12,\qquad \mathbf b^{\!\top}(M\one)^2=\tfrac13,\qquad \mathbf b^{\!\top}M^2\one=\tfrac16,
\end{equation}
weighted by the powers of $\Delta t$ with which they enter. The square is taken componentwise. This is a least squares problem in six variables that takes seconds and contains no physics. The resulting circuits were then used for the LL equation. In the rerun, all twelve improved, by factors from about 52 to
$4.4\times10^5$. Their errors with 25 windows lie between
$1.9\times10^{-10}$ and $3.5\times10^{-8}$, with a median of
$6.3\times10^{-10}$ (Fig.~\ref{fig:design}a).

It is tempting to impose only the first condition. We tried, and it does not work reliably. With the weights $\mathbf b$ alone under control, the stages keep their own defects and some circuits get worse. Once the four conditions are imposed, the measured error exceeds Eq.~(\ref{eq:predict}) because terms of higher order take over.

\subsection{Sampling noise}

All circuit results so far use exact probabilities. On a device each expectation value would be estimated from $N_s$ shots, and the consequences depend on how the circuit is used. If the thirteen phases are sampled once and the features are rebuilt as trigonometric polynomials, the noise only moves the seven functions inside the same thirteen-dimensional space. The fit absorbs it. The median defect is $2.1\times10^{-6}$ with $10^3$ shots per phase and $4.6\times10^{-7}$ with $10^6$ (Fig.~\ref{fig:design}b), and no further quantum evaluation is needed.

Sampling the readout directly in every window is another matter. For the $M_Z$ circuit the fitted coefficients reach 3.4 in magnitude while the solution changes by at most 0.05 per window, so large contributions cancel. The accumulated standard deviation is $26/\sqrt{N_s}$. An absolute error of $10^{-3}$ in $g$ requires about $7\times10^8$ shots for each evaluation point. Gate noise would come on top of this.

\subsection{Leading logarithms in the angular continuum}\label{sec:continuum}

With the time error far below all others, we turn to the angular discretization. The slope at $t=0$ is $-13.18334746$ for $\Delta Y=\ln3$ and $-24$ for $\Delta Y=2$, equal to the analytical radiator. Extrapolated to $h=0$, the coefficient of the leading non-global term is $-110.201$ and $-117.110$ in the two cases, against $-110.2013$ and $-117.1104$ from Eq.~(\ref{eq:kng}).

\begin{figure}[t]
\centering
\includegraphics[width=\linewidth]{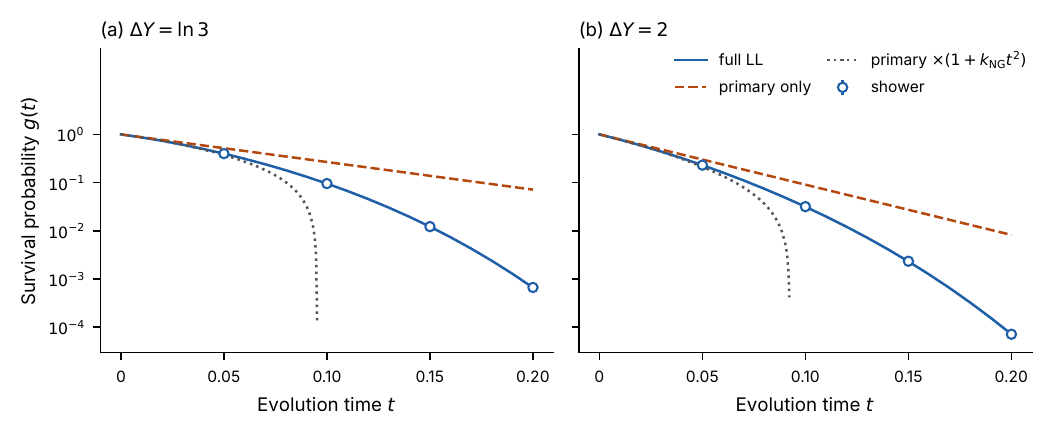}
\caption{Leading-logarithmic survival for (a) $\Delta Y=\ln3$ and (b) $\Delta Y=2$. Solid: solution of the BMS equation extrapolated to $h=0$. Dashed: primary emissions only. Dotted: primary result multiplied by $1+k_{\rm NG}t^2$. Points: dipole shower with cutoff $\eta_c=7$. The dotted curve stops where it becomes negative.}
\label{fig:ll}
\end{figure}

Figure~\ref{fig:ll} presents the evolution. Non-global emissions reduce the survival with respect to the primary result by 23\% at $t=0.05$ for both gaps. The truncated expansion in powers of $t$ follows the full solution only at early times and turns negative later, because $k_{\rm NG}$ is negative.

\begin{figure}[t]
\centering
\includegraphics[width=\linewidth]{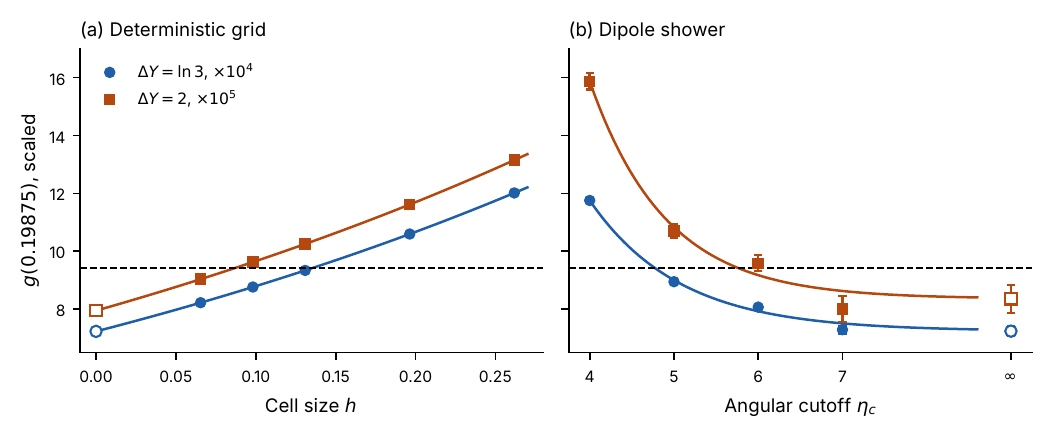}
\caption{Approach to the angular continuum at $t=0.19875$. (a) Deterministic grid against the cell size $h$. (b) Dipole shower against the angular cutoff. Filled symbols: finite regulator. Open symbols: extrapolation. The dashed line is the value $9.43\times10^{-4}$ read from the histogram of Ref.~\cite{Schalch2024} for $\Delta Y=\ln3$.}
\label{fig:tail}
\end{figure}

The tail requires more attention. Table~\ref{tab:continuum} gives the continuum values obtained with the two regulators, which agree within their uncertainties at all times. Figure~\ref{fig:tail} shows the approach to the limit at $t=0.19875$, the centre of the last bin of the histogram in Ref.~\cite{Schalch2024}. For $\Delta Y=\ln3$ the grid extrapolates to $7.23\times10^{-4}$ and the shower to $(7.24\pm0.17)\times10^{-4}$. The published histogram has $9.43\times10^{-4}$ there. The shower-based code, with 22 polar and 44 azimuthal nodes in its LL solver, gave $9.47\times10^{-4}$. Taken at face value the two agree at the level of 0.5\%. The agreement is an accident of two finite regulators: our own shower gives $(8.95\pm0.07)\times10^{-4}$ with $\eta_c=5$ and $(11.75\pm0.08)\times10^{-4}$ with $\eta_c=4$.

\begin{table}[t]
\centering\small
\caption{Survival probability in the angular continuum. Grid: extrapolation in $h$ from five spacings, with the spread among polynomial fits. Shower: extrapolation in $\eta_c$ from four cutoffs, with the statistical error. At the two largest times the grid spread understates the true uncertainty, and the shower error is the safer guide.}
\label{tab:continuum}
\begin{tabular}{ccccc}
\toprule
 & \multicolumn{2}{c}{$\Delta Y=\ln3$} & \multicolumn{2}{c}{$\Delta Y=2$}\\
$t$ & Grid & Shower & Grid & Shower\\
\midrule
0.05 & $0.3993(1)$ & $0.3991(3)$ & $0.23041(6)$ & $0.2306(2)$\\
0.10 & $9.544(11)\times10^{-2}$ & $9.544(15)\times10^{-2}$ & $3.162(4)\times10^{-2}$ & $3.169(8)\times10^{-2}$\\
0.15 & $1.222(2)\times10^{-2}$ & $1.220(6)\times10^{-2}$ & $2.319(4)\times10^{-3}$ & $2.32(3)\times10^{-3}$\\
0.19875 & $7.230(4)\times10^{-4}$ & $7.2(2)\times10^{-4}$ & $7.946(7)\times10^{-5}$ & $8.4(5)\times10^{-5}$\\
0.20 & $6.637(5)\times10^{-4}$ & $6.7(2)\times10^{-4}$ & $7.193(7)\times10^{-5}$ & $7.5(5)\times10^{-5}$\\
\bottomrule
\end{tabular}
\end{table}

Why is the tail so sensitive? At late times a dipole survives only if no radiation approaches the gap, and emissions are confined to a shrinking region around the jet axes, as already noted in Ref.~\cite{DasguptaSalam2002}. The effect is analogous to the travelling front of the BK equation. A polar grid with few nodes near the axis, or a shower with a moderate cutoff, cannot follow it to large rapidities.

For phenomenology the effect is small. The largest value $|\lambda|=0.5$ considered below corresponds to $t=0.061$ with five flavours, and at $t=0.05$ the production grid is within one part in a thousand of the continuum. The lesson is about benchmarks: agreement between two calculations at finite resolution is not evidence that either has converged.

\subsection{Hard, soft and running contributions}\label{sec:pieces}

We now consider the NLL coefficient normalized to the LL result, $\sigma_{\rm NLL}/[\as(M_Z)\sigma_{\rm LL}]$, for a transverse-energy veto with $\Delta Y=2$. Apart from the two-loop insertion, every contribution follows from Section~\ref{sec:maps} without Monte Carlo input.

Some checks are available at $t=0$. The soft function for an energy veto equals $-3.66192225$, in agreement with the shower-based code to all digits, and it vanishes for the transverse-energy veto. The hard coefficient $C_h$ of $e^+e^-$ annihilation with $C_F=4/3$ is $23.878$ for $\Delta Y=\ln3$ (shower-based code: $23.87811$). Before the inclusive subtraction, and for $C_F=3/2$ and $\Delta Y=2$, we find $48.611$ (shower-based code: $48.61151$).

\begin{figure}[t]
\centering
\includegraphics[width=0.78\linewidth]{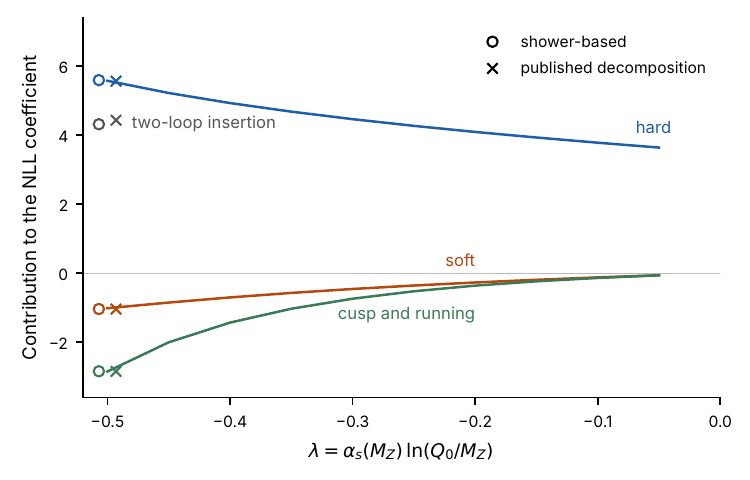}
\caption{Contributions to the normalized NLL coefficient for
$\Delta Y=2$ and five flavours. Lines show the results of this work
extrapolated to $h=0$, with $C_F=C_A/2$ in $\beta_1$. At $\lambda=-0.5$,
circles show the shower-based results and crosses show values
obtained from Figs.~3 and 4 of Ref.~\cite{BHS2026}.
Table~\ref{tab:pieces} gives the extraction and subtraction details.}
\label{fig:nll}
\end{figure}

Figure~\ref{fig:nll} shows the three contributions as functions of
$\lambda$ after extrapolation to $h=0$. Table~\ref{tab:pieces}
compares their values at $\lambda=-0.5$ with the shower-based code
and with the Lorentz-subtraction results for a transverse-energy
veto from Ref.~\cite{BHS2026}. The hard entries differ by less than
$0.6\%$ and the soft entries by less than $3\%$. For cusp and running,
we obtain $-2.882$ with $C_F=4/3$ and $-2.847$ with $C_F=C_A/2$
inside $\beta_1$. The leading-colour value is closer to both
comparison results.

\begin{table}[t]
\centering\small
\caption{Decomposition of the NLL coefficient at $\lambda=-0.5$ for
$\Delta Y=2$ and five flavours. For Ref.~\cite{BHS2026}, the hard,
soft and two-loop terms were digitized from the Lorentz-subtraction
curves in Fig.~3, and the total and its error-bar half-width from
the transverse-energy panel of Fig.~4. In the shower-based and
reference columns, the cusp-and-running entry is the total minus
the hard, soft and two-loop contributions.}
\label{tab:pieces}
\begin{tabular}{lccc}
\toprule
Contribution & This work & Shower-based & Ref.~\cite{BHS2026}\\
\midrule
Hard & $5.580\pm0.005$ & 5.5991 & 5.5695\\
Soft & $-1.013\pm0.008$ & $-1.0353$ & $-1.0376$\\
Cusp and running & $-2.847\pm0.001$ & $-2.8402$ & $-2.844$\\
Two-loop insertion & -- & 4.3199 & 4.4374\\
\midrule
Total & -- & $6.0435\pm0.0229$ & $6.1256\pm0.0277$\\
\bottomrule
\end{tabular}
\end{table}

\subsection{Two-loop insertion and total coefficient}\label{sec:insertion}

For the insertion we rely on the shower ensemble. The final run has $1.2\times10^6$ master histories in eight batches, four draws per interval, $4\,194\,304$ scrambled Sobol points for the Born anchor, a $22\times64$ continuation grid and a cutoff $\eta_c=8$. Real and virtual contributions of opposite sign cancel strongly. Sharing the shower histories and the angular draws between them reduces the largest standard deviation between batches from 32.85 to 0.157 in the isolated test of the $K^{(b)}$ kernel.

At $\lambda=-0.5$, the shower-based total is $6.044\pm0.023$,
where the error comes from angular sampling. The total digitized
from Fig.~4 of Ref.~\cite{BHS2026} is $6.126\pm0.028$. The totals
differ by $1.34\%$, or about $2.3$ times the quadrature sum of the
two quoted errors. The largest component difference is in the
two-loop insertion, $4.320$ versus $4.437$. Subtracting our hard,
soft and cusp-and-running contributions from the digitized total
gives an inferred insertion of $4.405$, with an indicative
quadrature spread of $0.029$. Changing the cutoff from 8 to 9 moves
our total by $0.018\pm0.055$. In an earlier run, refining the angular
continuation grid from $14\times36$ to $18\times48$ moved the total
by up to $0.054$.

\begin{figure}[t]
\centering
\includegraphics[width=\linewidth]{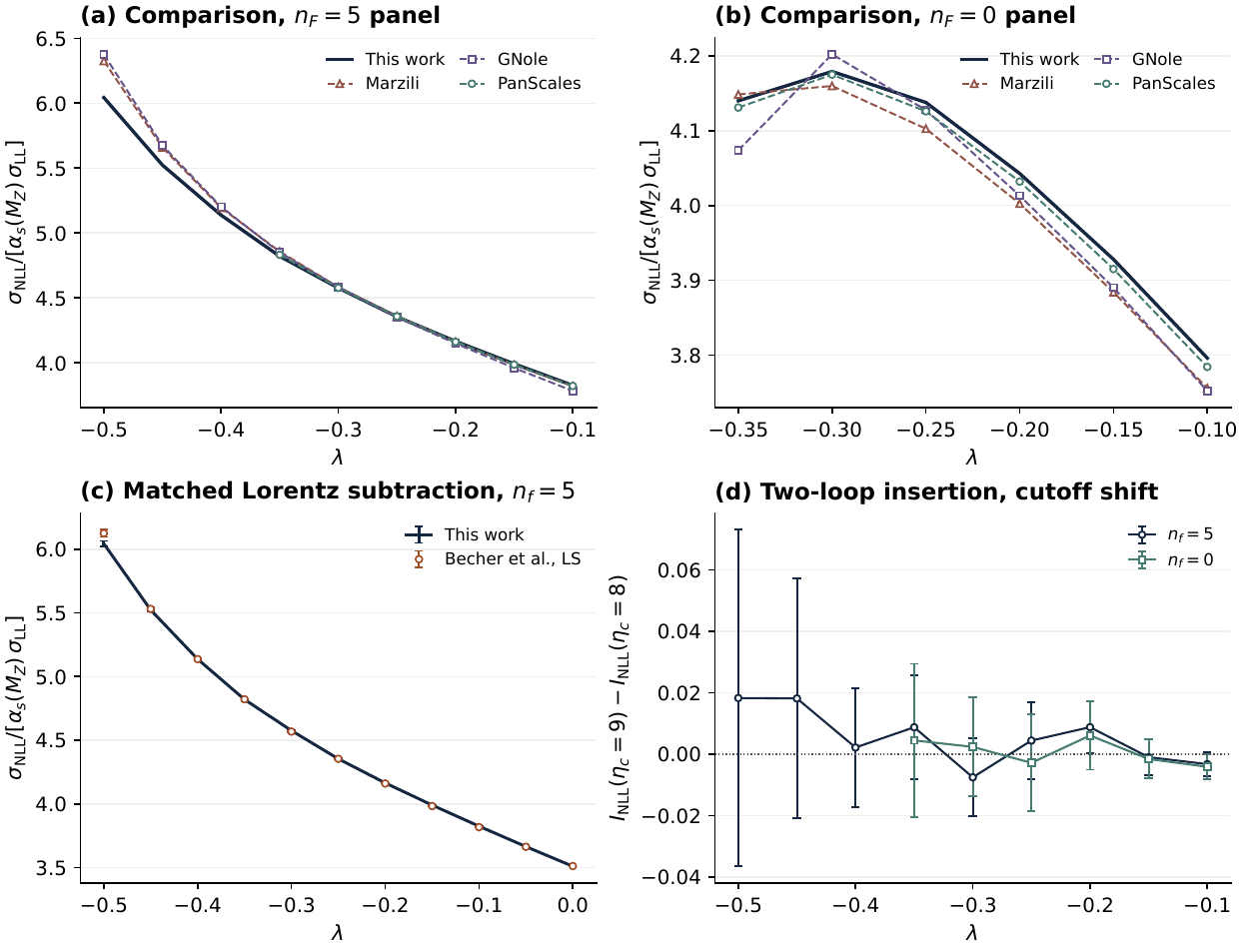}
\caption{Normalized NLL gap coefficient and cutoff dependence of
the two-loop insertion. Panels (a) and (b) compare the present
calculation with the curves digitized from Figs.~3.17 and 3.18 of
Ref.~\cite{Schalch2024}, respectively. The panel titles retain the
thesis flavour labels. Panel (c) compares the five-flavour result
with the Lorentz-subtraction curve for the transverse-energy veto
in Fig.~4 of Ref.~\cite{BHS2026}. The error bars in (c) show the
angular-sampling standard error for this work and the digitized
error-bar half-width for the reference. Panel (d) shows the change
in the normalized two-loop insertion between $\eta_c=8$ and 9,
with paired batch standard errors.}
\label{fig:nlltotal}
\end{figure}

Ref.~\cite{PanScales2023} documents a GNole comparison in which
$n_f=0$ is used for the real contribution and its counterterm,
with $n_f=5$ in the running coupling and inclusive $K_{\rm CMW}$.
Ref.~\cite{Schalch2024} identifies the flavour settings of the
comparison panels. The settings of the individual GNole curves
are unspecified there. We show those curves for historical
context and use the matched Lorentz-subtraction result of
Ref.~\cite{BHS2026} for the quantitative five-flavour comparison.

For the cutoff check we use
$I_{\rm NLL}(\lambda;\eta_c)=
\mathcal I(t(\lambda);\eta_c)/(4\pi g(t(\lambda)))$.
The two cutoff runs use the same $22\times64$ LL continuation grid.
The numerical data include the insertion at each cutoff, its
batch-level values, and the paired differences as functions of
$\lambda$.

\subsection{Matched gap fractions}\label{sec:collider}

Table~\ref{tab:collider} collects the matched results at $Q_0=2\GeV$.
The baseline uses 18 polar nodes per jet, 52 azimuths, 60 time windows
and $6.8\times10^5$ master histories for each gap. Over the baseline
veto-scale grids the central predictions from both feature maps agree
with direct integration to within $4\times10^{-6}$. The baseline hadronic cross sections are computed
at $\sqrt{s}=13.6\TeV$ with the central member of
\texttt{NNPDF23\_nlo\_as\_0119\_qed}~\cite{NNPDF23QED,LHAPDF6}.
For each baseline result we report its value at $x_s=1$ and the
minimum and maximum obtained with $x_s\in\{1/2,1,2\}$.
The angular sampling standard error in the three rows of
Table~\ref{tab:collider} is $0.0004$, $0.0004$ and $0.0002$, respectively.

We repeat the hadronic benchmarks with the NLO set
\texttt{NNPDF40\_nlo\_as\_01180} with $\alpha_s(M_Z)=0.118$~\cite{NNPDF40,LHAPDF6}.
For each member we recompute the PDF luminosities, the hard matching
and the fixed-order contributions using the direct numerical
integrator and the same angular ensemble. The central value and soft-scale
envelope use member~0. The PDF uncertainty is the sample standard
deviation of the 100 replica predictions at $x_s=1$ and is quoted
separately from the soft-scale envelope. The lower panel of
Table~\ref{tab:tev} collects all five NNPDF4.0 hadronic benchmarks.
The soft-scale variation is larger than the replica standard deviation
at each benchmark.

\begin{table}[t]
\centering\small
\caption{Matched NLL+NLO gap fractions at $Q_0=2\GeV$. Square brackets
give the baseline soft-scale envelopes.}
\label{tab:collider}
\begin{tabular}{@{}llccc@{}}
\toprule
Process & $Q$ & $\Delta Y$ & Baseline & Ref.~\cite{Schalch2024}\\
\midrule
$e^+e^-$ & $M_Z$ & $\ln3$ & \shortstack{$0.5967$\\$[0.5827,0.6190]$} & 0.5741\\[0.3em]
$pp\to Z$ & $M_Z$ & $\ln3$ & \shortstack{$0.5256$\\$[0.5043,0.5503]$} & 0.5102\\[0.3em]
$pp\to\ell^+\ell^-$ & $1\TeV$ & $2$ & \shortstack{$0.1453$\\$[0.1038,0.1802]$} & 0.1459\\[0.3em]
\bottomrule
\end{tabular}
\end{table}

At the $Z$ mass the baseline results lie above the thesis by $3.9\%$
and $3.0\%$ at $Q_0=2\GeV$. The thesis combines the NLL correction with
an LL input at full colour~\cite{HattaUeda2013}, while our baseline uses
leading-colour evolution raised to the power $\rho$. Replacing our LL
input by the full-colour result gives $0.5498$ and $0.4758$, below the thesis
by $4.2\%$ and $6.7\%$. The choice of LL input shifts these predictions
by $8$ to $9.5\%$. The thesis results may also inherit the issue of
evanescent angles. We cannot separate these effects with the present data.

At $Q=1\TeV$ the agreement of the baseline central values at $2\GeV$ does
not extend to the whole range (Table~\ref{tab:tev}). The largest absolute
difference over the baseline veto-scale grid is $0.031$. Fixed order is
unreliable at small $Q_0$. At $2\GeV$ it gives $0.5096$ with
$\mu_r=\mu_f=Q$ and $-0.0789$ with $\mu_r=\mu_f=Q_0$.

\begin{table}[t]
\centering\small
\caption{Baseline dilepton gap fractions at $Q=1\TeV$ and $\Delta Y=2$
(upper panel) and NNPDF4.0 hadronic benchmarks (lower panel).
Square brackets give soft-scale envelopes. The PDF replica standard
deviation (SD) is evaluated at $x_s=1$.}
\label{tab:tev}
\begin{tabular}{@{}cccc@{}}
\toprule
$Q_0$ (GeV) &
\shortstack{Baseline LL\\(leading colour)} &
\shortstack{Baseline\\NLL+NLO} &
\shortstack{NLL+NLO\\Ref.~\cite{Schalch2024}}\\
\midrule
2 & \shortstack{$0.0870$\\$[0.0370,0.1544]$} & \shortstack{$0.1453$\\$[0.1038,0.1802]$} & 0.1459\\[0.3em]
10 & \shortstack{$0.2774$\\$[0.1905,0.3736]$} & \shortstack{$0.3859$\\$[0.3348,0.4323]$} & 0.4049\\[0.3em]
20 & \shortstack{$0.3917$\\$[0.2942,0.4945]$} & \shortstack{$0.5132$\\$[0.4611,0.5604]$} & 0.5357\\[0.3em]
200 & \shortstack{$0.9795$\\$[0.9612,0.9894]$} & \shortstack{$0.9613$\\$[0.9544,0.9650]$} & 0.9599\\[0.3em]
\bottomrule
\end{tabular}
\par\medskip
\textit{NNPDF4.0 NLO hadronic benchmarks}\par\smallskip
\begin{tabular}{@{}lrrrr@{}}
\toprule
Benchmark & $Q_0$ (GeV) & NLL+NLO & Soft-scale envelope & PDF replica SD\\
\midrule
$pp\to Z$ at $M_Z$ & 2 & 0.53263 & [0.5111, 0.5576] & 0.00040\\
Dilepton at $1\TeV$ & 2 & 0.16358 & [0.1223, 0.1983] & 0.00004\\
Dilepton at $1\TeV$ & 10 & 0.40370 & [0.3540, 0.4488] & 0.00010\\
Dilepton at $1\TeV$ & 20 & 0.52846 & [0.4782, 0.5741] & 0.00012\\
Dilepton at $1\TeV$ & 200 & 0.96273 & [0.9561, 0.9663] & 0.00015\\
\bottomrule
\end{tabular}
\end{table}

\begin{figure}[t]
\centering
\includegraphics[width=\linewidth]{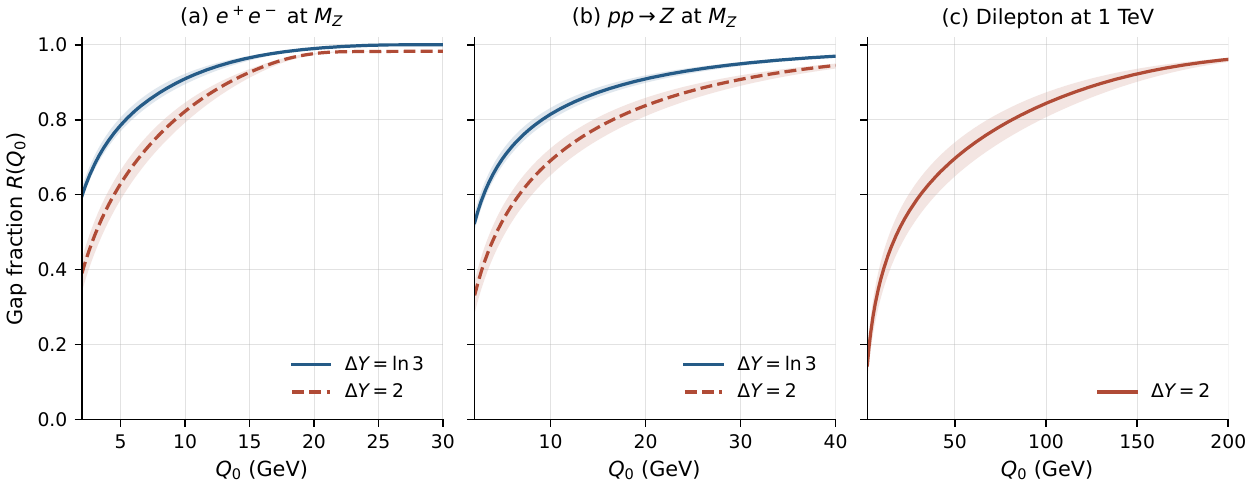}
\caption{Baseline matched NLL+NLO gap fractions as functions of the
veto scale. Panels (a) and (b) show the two gap widths at $Q=M_Z$.
Panel (c) shows dilepton production at $Q=1\TeV$ and $\Delta Y=2$.
Bands are the envelopes of the predictions at $x_s=1/2,1,2$.
The hadronic curves use the baseline NNPDF2.3 input.}
\label{fig:collider}
\end{figure}

Figure~\ref{fig:collider} shows the baseline matched predictions over
the available veto-scale grids. The comparison at the $Z$ mass for both
gap widths is given in Table~\ref{tab:gap2}.

\subsection{A wider gap at the \texorpdfstring{$Z$}{Z} mass}\label{sec:gap2}

Table~\ref{tab:gap2} compares gaps of width $\Delta Y=\ln3$ and $\Delta Y=2$
at $Q=M_Z$. The wider gap can contain two partons of the $e^+e^-$ final
state, and the veto acts on the sum of their transverse energies. At
$Q_0=2\GeV$, widening the gap lowers the baseline gap fraction from
$0.597$ to $0.390$ in $e^+e^-$ annihilation and from $0.526$ to $0.331$
in $Z$ production, reductions of approximately $35\%$ and $37\%$.
The reductions decrease as $Q_0$ increases.

Figure~4(a) of Ref.~\cite{Higgs2026} gives an updated Drell--Yan benchmark
at $\sqrt{s}=13.6\TeV$, $Q=\mu_h=\mu_f=M_Z$ and $\Delta Y=2$.
We repeated our wider-gap $pp\to Z$ calculation with member~0 of the same
parton distribution set, \texttt{NNPDF40\_nlo\_as\_01180},
using the colour prescription for $Q=M_Z$ described above.
The lower panel of Table~\ref{tab:gap2} compares our result with the NLL+NLO
curve and soft-scale band digitized from that figure. At $Q_0=2$, $10$ and
$20\GeV$, our central predictions exceed the digitized values by approximately
$0.065$, $0.036$ and $0.023$. The soft-scale bands overlap at all three points.

\begin{table}[t]
\centering\small
\caption{Matched NLL+NLO gap fractions at $Q=M_Z$. The upper panel
compares the two baseline gap widths. The lower panel compares the
$\Delta Y=2$ Drell--Yan predictions with NNPDF4.0. Values digitized from
Fig.~4(a) of Ref.~\cite{Higgs2026} are approximate. Square brackets
give the soft-scale envelopes.}
\label{tab:gap2}
\begin{tabular}{@{}ccccc@{}}
\toprule
 & \multicolumn{2}{c}{$e^+e^-$} & \multicolumn{2}{c}{$pp\to Z$}\\
\cmidrule(lr){2-3}\cmidrule(lr){4-5}
$Q_0$ (GeV) & $\Delta Y=\ln3$ & $\Delta Y=2$ & $\Delta Y=\ln3$ & $\Delta Y=2$\\
\midrule
2 & 0.5967 & 0.3898 & 0.5256 & 0.3312\\
10 & 0.9094 & 0.8224 & 0.8148 & 0.6911\\
20 & 0.9902 & 0.9765 & 0.9091 & 0.8377\\
\bottomrule
\end{tabular}
\par\medskip
\textit{Drell--Yan at $\Delta Y=2$ with NNPDF4.0}\par\smallskip
\begin{tabular}{@{}ccc@{}}
\toprule
$Q_0$ (GeV) & This work & Fig.~4(a) of Ref.~\cite{Higgs2026}\\
\midrule
2 & \shortstack{$0.338$\\$[0.291,0.377]$} & \shortstack{$0.273$\\$[0.206,0.334]$}\\[0.3em]
10 & \shortstack{$0.696$\\$[0.656,0.729]$} & \shortstack{$0.659$\\$[0.609,0.699]$}\\[0.3em]
20 & \shortstack{$0.841$\\$[0.813,0.862]$} & \shortstack{$0.818$\\$[0.782,0.843]$}\\[0.3em]
\bottomrule
\end{tabular}
\end{table}

\section{Discussion and outlook}\label{sec:discussion}

The question that opened this work was what a feature map contributes to the solution of an evolution equation. For fixed maps the answer fits in two small numbers. They are properties of the functions and the nodes, they can be computed in milliseconds, and they decide the error of a nonlinear problem with tens of thousands of coupled components. We find it remarkable that the estimate survives without adjustment from $10^{-10}$ to $10^{-4}$. It gives a practical test for anybody who proposes a circuit as a solver: compute $\delta_0$ first.

Nothing in our results favours the quantum map. A polynomial basis of equal size is better by orders of magnitude, entangling gates bring no gain, and the number of shots needed to sample the readout directly is prohibitive. These statements hold for one circuit family with three qubits, a single scalar input and an equation with smooth solutions. They do not rule out that maps of several variables, for instance in the angular coordinates, behave differently. There the counting of functions is less favourable to polynomials, and the order conditions would be replaced by the approximation properties of the map in two or three dimensions. We regard that as the natural continuation.

Trained networks fall outside the equivalence of Section~\ref{sec:maps}. If the inner parameters change from window to window, so does the tableau, and the equivalence holds only step by step. Within a step, however, the final readout is still linear, so Eq.~(\ref{eq:defects}) can be evaluated on the trained features as a diagnostic. It could also be added to the loss.

On the physics side, the continuum values of Table~\ref{tab:continuum} can serve as a reference for other codes. Two limitations remain. The grid converges only at first order in the cell size because of the logarithm at the edge of the gap, and a mesh adapted to that edge would do better. And the two-loop insertion still comes from a shower. Since the operator $\mathcal K^{(2)}$ acts on products of survivals that the grid already provides, a deterministic evaluation seems within reach. It would settle the 2.6\% difference in that contribution and remove the last source of statistical noise from the NLL coefficient.

\section*{Data and code availability}
The data and code will be available on a reasonable request.

\section*{CRediT authorship contribution statement}
All authors contributed equally.

\section*{Declaration of competing interest}
The authors do not have competing interests.

\section*{Acknowledgements}
AR acknowledges support from SECIHTI (Mexico) and CIC-UMSNH (Mexico) under grants CBF-2026-465 and 18371, respectively.

\appendix
\section{Derivation of the modified equation}\label{app:modified}

One step of the method defined by Eqs.~(\ref{eq:rk1}) and (\ref{eq:rk2}), applied to $Y'=F(Y)$, has the expansion
\begin{equation}
Y_1=Y_0+\Delta t\,(1+\delta_0)F+\Delta t^2\left(\tfrac12+\delta_1\right)DF\,F+\mathcal O(\Delta t^3),
\end{equation}
where $F$ and its derivative $DF$ are evaluated at $Y_0$. We look for an equation $\tilde Y'=(1+\delta_0)F+\Delta t\,e\,DF\,F$ whose exact flow coincides with $Y_1$. Its solution after a time $\Delta t$ is
\begin{equation}
\tilde Y(\Delta t)=Y_0+\Delta t\left[(1+\delta_0)F+\Delta t\,e\,DF\,F\right]+\tfrac12\Delta t^2(1+\delta_0)^2DF\,F+\mathcal O(\Delta t^3).
\end{equation}
Equating the terms of second order gives $e=\tfrac12+\delta_1-\tfrac12(1+\delta_0)^2=\delta_1-\delta_0-\tfrac12\delta_0^2$, and the last term is negligible. Equation~(\ref{eq:modified}) follows. The defects of third order contribute at relative order $\Delta t^2$. For the Legendre basis they vanish as well, and the first nonzero term appears at a much higher order.

When $x$ belongs to the span of the features, the constant function belongs to the span of the derivatives, the least squares fit reproduces it exactly, and $\sum_jb_j=\int_0^1\dd x=1$. The same argument with $x^2$ gives $\delta_1=0$, provided that $x$ is also present.

\section{Numerical settings and additional checks}\label{app:checks}

Table~\ref{tab:angles} lists the circuit angles for the collider fits
and the separate LL fit. The collider angles are used in
Table~\ref{tab:maps}. For the LL fit, the angles were trained on two
windows using six polar nodes per jet and 12 azimuthal nodes, then
held fixed for 50 windows on the production grid.

The LL curves of Fig.~\ref{fig:ll} use cells of side
$h=2\pi/n_\varphi$ with $n_\varphi=24$, 32, 48, 64 and 96, and a
classical fourth-order Runge--Kutta integrator with
$\Delta t=2.5\times10^{-3}$. Extending the grid from $\eta=8$ to
$\eta=10$ at $n_\varphi=32$ changes $g(0.2)$ by 0.1\%. The LL and
soft results of the shower-based code were compared with the DOP853
integrator of the Dormand--Prince family \cite{DormandPrince1980}.
The showers have $2\times10^7$ events for $\eta_c=4$ and 5,
$1.2\times10^7$ for $\eta_c=6$ and $4\times10^6$ for $\eta_c=7$.
The independent replay covered 281 time-basis configurations, all
12 circuit-design seeds, 200 LL curve points, 10 angular-grid endpoint
cases and 50 NLL grid points. The LL curve values agree with the
archived values to numerical precision. The shower replay used
$1.12\times10^8$ events with fresh seeds. The survival probabilities
differed by at most 1.78 combined sampling standard errors. The
convergence and circuit-design plots use the rerun outputs.

\begin{table}[t]
\centering\small
\caption{Circuit angles in radians for the collider and LL fits.
The two processes at $M_Z$ with $\Delta Y=\ln3$ share one collider
circuit.}
\label{tab:angles}
\begin{tabular}{llccc}
\toprule
Setting & Layer & Wire 0 & Wire 1 & Wire 2\\
\midrule
$M_Z$, $\Delta Y=\ln3$ & $R_Y$ & 1.463446 & 0.176230 & 1.567768\\
 & $R_X$ & 0.944905 & $-0.990196$ & 3.022117\\
$M_Z$, $\Delta Y=2$ & $R_Y$ & 1.448049 & $-0.002740$ & 1.577888\\
 & $R_X$ & 0.371264 & $-1.264481$ & 1.686753\\
$1\TeV$, $\Delta Y=2$ & $R_Y$ & 1.480854 & $-0.000649$ & 1.577028\\
 & $R_X$ & 0.363704 & $-1.260438$ & 1.665252\\
LL fit, $\Delta Y=\ln3$ & $R_Y$ & 0.826538376328 & $-0.017671631402$ & 1.424103800449\\
 & $R_X$ & 0.602822096884 & $-1.450324991170$ & 1.344570066280\\
\bottomrule
\end{tabular}
\end{table}

The isolated test of the $K^{(b)}$ kernel uses $\Delta Y=2$, $C_A=2C_F=3$ and five flavours in the running. Its Born slope in the continuum is 457.794. Sobol estimates give $453.562\pm0.100$ at cutoff 5 and $457.686\pm0.294$ at cutoff 8. Table~\ref{tab:isolated} reports the RMSE against the corresponding curves of Ref.~\cite{Schalch2024}. For the full Born angular decomposition the continuum values are 584.75497 for the gluonic term and $-21.89192$ per light flavour, with finite-cutoff estimates $585.558\pm1.424$ and $-21.925\pm0.068$.

\begin{table}[t]
\centering\small
\caption{Isolated insertion: RMSE against 40 time bins digitized from Ref.~\cite{Schalch2024}.}
\label{tab:isolated}
\begin{tabular}{lc}
\toprule
Comparison & RMSE\\
\midrule
Figure 3.11a, spherical proposal & 0.857\\
Figure 3.11b, relative-angle proposal & 0.414\\
Figure 3.12b, combined term, cutoff 5 & 0.367\\
Figure 3.13b, combined term, cutoff 8 & 0.139\\
Figure 3.14, paired sum & 0.146\\
\bottomrule
\end{tabular}
\end{table}

\begin{figure}[t]
\centering
\includegraphics[width=0.88\linewidth]{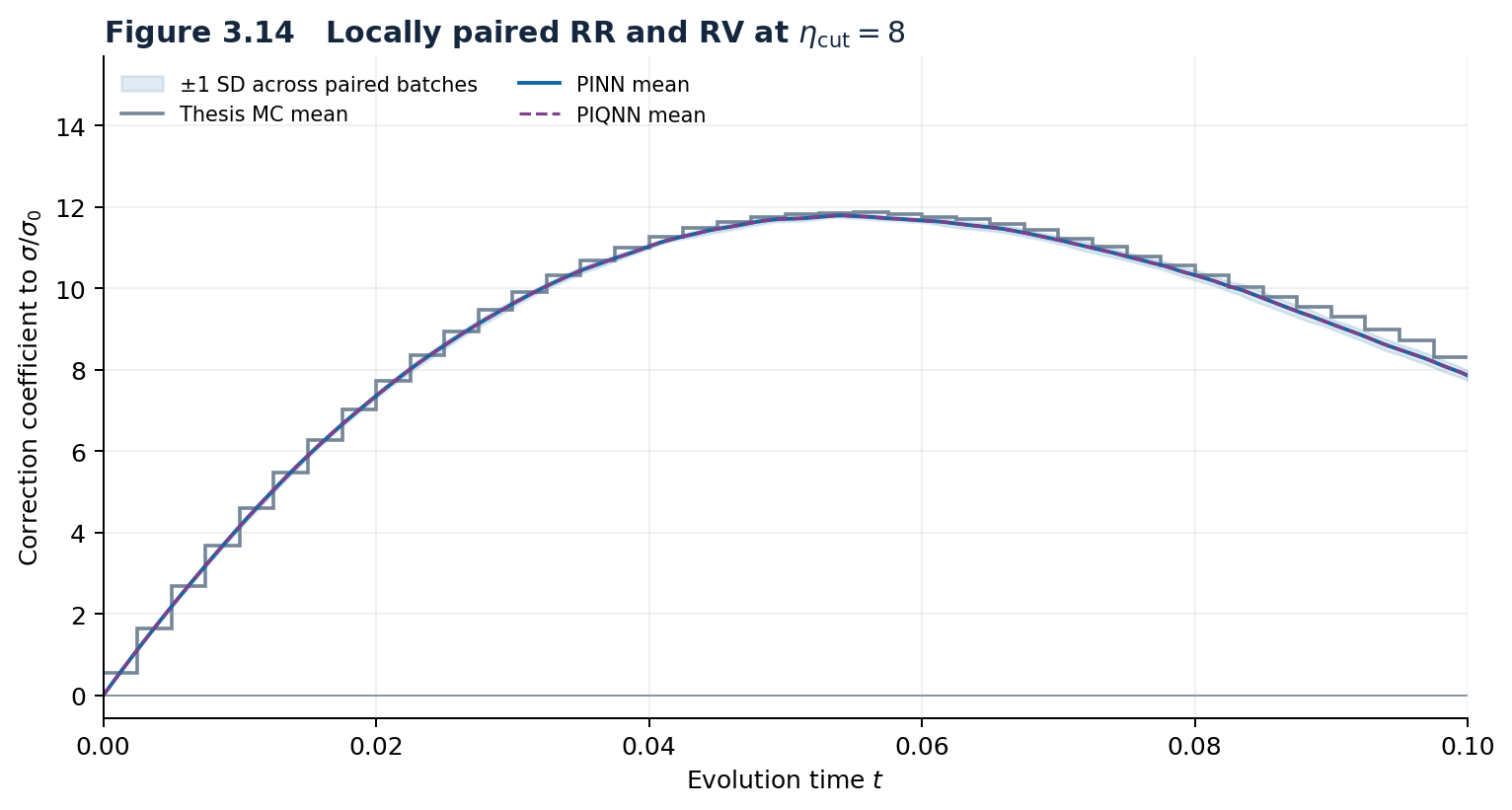}
\caption{Isolated $K^{(b)}$ insertion with locally paired double-real and
real--virtual contributions at $\eta_c=8$. The lines are the mean PINN
and PIQNN results. The band shows one standard deviation across paired
batches. The stepped line is the comparison digitized from Fig.~3.14 of
Ref.~\cite{Schalch2024}.}
\label{fig:paired-insertion}
\end{figure}

Figure~\ref{fig:paired-insertion} shows the sum of the locally paired
real--virtual and double-real terms. At $\eta_c=8$, the maximum standard
deviation across paired batches is $0.157$. Combining the marginal
branch variances as for independent samples gives an estimated maximum
standard deviation of $32.85$. The pairing preserves the cancellation
between the signed contributions within each sample.

The inclusive NLO factors are 1.03788 for $e^+e^-$ annihilation, 1.23691 for $Z$ production and 1.31193 for the $1\TeV$ case. The first one equals $1+3C_Fa_h$ with $\as=0.119$, as it should. The finite Born hard coefficients are 23.87811, 11.12950 and 51.43142, of which we have verified the first.

\section*{Declaration of generative AI and AI-assisted technologies in the manuscript preparation process}

The authors used ChatGPT (OpenAI) and Claude Opus 5.5 (Antropic) to help draft, organize and edit the
manuscript and improve its clarity. The authors formulated the research
questions and directed the scientific work.

After using this tool, the authors reviewed and edited the content
and take full responsibility for the published article.

\bibliographystyle{elsarticle-num}
\bibliography{references}
\end{document}